\documentclass[a4paper,11pt]{article}
\usepackage{jinstpub} 
\usepackage{lineno,hyperref}
\usepackage{gensymb}
\usepackage{subcaption}
\usepackage{graphicx,tabularx}
\usepackage{ifthen}
\newcolumntype{P}[1]{>{\centering\arraybackslash}p{#1}}

\title{\boldmath Neutron irradiation and annealing of diodes from 8-inch p-type silicon wafers mimicking the HL-LHC fluence and annealing timeline}

\author[a,b,1]{Leena Diehl\note{Corresponding author.}}
\author[a,c]{Max Andersson}
\author[a,d]{Marie~Christin~M\"uhlnikel}
\author[a,e]{Ioanna~Kalfa}
\author[a,f]{Oliwia~Agnieszka~Ka\l{}uzi\'{n}ska}
\author[a]{Eva~Sicking}

\affiliation[a]{Experimental Physics department, CERN, Espl. des Particules 1, Geneva, Switzerland}
\affiliation[b]{University of Z\"urich, Physik-Institut, Winterthurerstrasse 190, 8057 Z\"urich,  Switzerland}
\affiliation[c]{Uppsala University, Box 35, 751 03 Uppsala, Sweden}
\affiliation[d]{Kirchhoff Institute for Physics, Heidelberg University,Im Neuenheimer Feld 227, Heidelberg, Germany}
\affiliation[e]{Delft University of Technology, Mekelweg 1, 2628 CD Delft, The Netherlands}
\affiliation[f]{Karlsruhe Institute of Technology, Engelbert-Arnold-Straße 4, 
Karlsruhe, Germany}
\emailAdd{leena.diehl@cern.ch}

\abstract{
High-energy physics experiments typically design and qualify their detector components by studying their performance at the maximum irradiation scenario possible. The real life operation of detectors in a particle collider experiment however evolves in a series of alternating irradiation and annealing periods. 
This study presents the experimental work of mimicking a realistic experimental calendar at the High-Luminosity LHC that the silicon sensors of CMS HGCAL will be exposed to. The currently foreseen long-term schedule of the HL-LHC includes 4 years of accelerator operation named Run 4, a 26-month Long Shutdown named LS4, followed by 6 years of operation named Run 5. During the long shutdown, the detectors are foreseen to be parked at a temperature elevated with respect to the operation temperature, which allows substantial annealing of the radiation damage collected during Run 4.
In order to mimic this operation scenario in the simplest way, CMS HGCAL silicon sensor diodes have been irradiated twice with reactor neutrons, first to a quarter of the final fluences and -- after performing several annealing steps at different temperatures -- to the final fluences expected in HGCAL, ranging between $\rm2\cdot10^{15}~n_{eq}/cm^{2}$ and $\rm1.5\cdot10^{16}~n_{eq}/cm^{2}$. A quarter of the full fluence is chosen since approximately a quarter of the luminosity is expected to be delivered during Run 4. The results from this campaign are compared to the results of a study where the samples were irradiated to the final fluence in one single irradiation.

}


\begin{document}
\maketitle
\flushbottom

\section{Introduction}
\label{sec:intro}

With the upgrade to the High-Luminosity Large Hadron Collider (HL-LHC), the largest particle accelerator in the world aims for a significant increase in luminosity in order to improve the potential for discoveries. 
The ten-fold increase in integrated luminosity will pose severe challenges to the detectors in terms of radiation tolerance and event pileup~\cite{Apollinari:2284929}. To address these challenges, the CMS Experiment will replace its current endcap calorimeter with the novel High Granularity Calorimeter (HGCAL) concept \cite{HGCAL-TDR}.
For the majority of the new sampling calorimeter, silicon sensors were selected due to their proven radiation hardness and rapid signal formation. These sensors are diced  into hexagonal shapes from 8-inch wafers, maximizing wafer area utilization and facilitating efficient tiling in a cylindrical endcap calorimeter~\cite{ HGCAL-TDR,CMSHGCAL:2022mtx}.

In previous measurement campaigns, the bulk radiation hardness and annealing behavior of the sensors were evaluated by irradiating test-structure diodes from the same wafers up to fluences comparable to the full sensors, followed by long-term annealing studies \cite{kaluzinska2025annealing,diehl2026temperature}. 
During the operational lifetime of the HL-LHC, the HGCAL will experience gradual irradiation interspersed with intermittent annealing during long shutdown (LS) periods and technical stops, 
during which the detector will be warmed up from its operating temperature of $-35^\circ$C to a planned idle temperature of $0^\circ$C. The majority of this annealing will occur after Run 4 during the 26 months long shutdown (LS4), scheduled from 2034 to 2036. 

To simulate the effect of intermittent annealing in a laboratory setting, several silicon sensors were irradiated to a quarter of the total expected fluence, corresponding to the integrated fluence of Run~4.  Following electrical characterization and charge collection measurements across several annealing steps within the beneficial-annealing regime, the sensors were re-irradiated to the full expected fluence (corresponding to Run 5) and subjected to the same sequence of measurements and annealing steps. This study refers to this procedure as the Double Irradiation campaign (DI), consisting of a First Round (DI FR) and a Second Round (DI SR), with annealing performed between the two irradiation stages. Sensor performance under intermittent annealing is compared against sensors subjected to a Single Irradiation campaign (SI) directly to the full end-of-life fluence.

Because annealing at $0^\circ$C is impractical on the required project timescale and introduces significant systematic uncertainties, annealing was instead performed at elevated temperatures of $20.5^\circ$C, $40.0^\circ$C and $60.0^\circ$C. Key metrics such as leakage current, the saturation voltage derived from capacitance-voltage (CV) measurements and the charge collection (CC) from TCT-measurements (Transient Current Technique, \cite{kramberger2014advanced}) were evaluated to determine whether the intermittent annealing pause positively or negatively impacts sensor performance.
While this publication focuses on the main results of the Double Irradiation to Single Irradiation comparison, with many observables averaged over the studied phase space, all individual distributions can be found in \cite{Andersson}.

This paper is structured as follows: first, the devices under test, experimental setup, measurement methods, and a summary of systematic uncertainties are introduced. The results are then presented in dedicated sections discussing saturation voltage, charge collection, and leakage current, before concluding with a summary of the main findings.

\section{Devices Under Test}
\label{sec:sensors}
The silicon pad sensors used for this study are DC-coupled, planar, high resistivity p-type sensors produced on 8-inch wafers by Hamamatsu Photonics K.K\footnote{\url{https://www.hamamatsu.com/eu/en.html}}.
Three different active thicknesses and two production processes are evaluated. 
300~\textmu m and 200~\textmu m sensors were produced in the float zone (FZ) process, thinned down from a 600~\textmu m thick wafer, while the wafers holding the 120~\textmu m sensors are produced in the epitaxial (EPI) process on top of a low-resistivity handling wafer thinned down to $\sim$180\,\textmu m thickness, yielding a total sensor thickness of $300\,\upmu$m.
For this irradiation campaign, square single pad diodes ($5\,\mathrm{mm}\times5\,\mathrm{mm}$) surrounded by a singular guard ring were used. These diodes are part of the test structures fabricated on the same wafers as the full-scale sensors designated for HGCAL.

Samples were irradiated with neutrons at the TRIGA reactor at the Jožef Stefan Institute in Ljubljana, Slovenia~\cite{SNOJ2012483, AMBROZIC2017140}, where the fluence uncertainty is estimated at $10\%$ from the irradiation facility for each irradiation. The samples were divided into three batches, each annealed at a specific temperature: $20.5^\circ$C, $40.0^\circ$C or  $60.0^\circ$C. 
Each batch contains seven sensors representing unique thickness and fluence combinations, summarized in Table \ref{tab:Overview}. A similar table for the SI campaign sensors can be found in \cite{diehl2026temperature}.
The $20.5^\circ$C batch contains only six sensors, as the 200\,\textmu m sensor targeted for $\rm6\cdot10^{15}\,n_{eq}/cm^{2}$ broke during transport before the second irradiation round,preventing post-full-fluence measurements. The results of this study are compared to the results of the Single Irradiation campaign \cite{diehl2026temperature}, which was ongoing at the start of this campaign.

\begin{table}
    \centering
        \caption{Overview of the DI samples available per annealing temperature batch including thickness, first round irradiation fluence, second round irradiation fluence and final irradiation fluence, and the estimated equivalent time of annealing at $60.0^\circ$C accumulated during irradiation. The estimation was performed separately for FZ ($200\,\upmu$m and $300\,\upmu$m) and EPI ($120\,\upmu$m) sensors for the full fluence based on \cite{diehl2026temperature}.}
    \begin{tabular}{|P{21mm}|P{21mm}|P{21mm}|P{21mm}|P{21mm}|P{21mm}|}
    \hline
   Thickness [$\upmu$m] & Round 1 Fluence [$10^{14}\mathrm{n_{eq}\,cm^{-2}}$] & Round 1 est. initial $60.0^\circ$C [min]&  Round 2 Fluence [$10^{14}\mathrm{n_{eq}\,cm^{-2}}$]&
  Round 2 est. initial $60.0^\circ$C [min] & Full Fluence [$10^{14}\mathrm{n_{eq}\,cm^{-2}}$] \\
         \hline
          300 & $5$ & - & $15$ & $0.5\substack{+0.5 \\ -0.4}$&$20$\\\hline
         \hspace{0.4cm}300 \newline 200 & \vspace{0.008cm} $10$ & - &\vspace{0.008cm}  $30$&\vspace{0.008cm} $4.3\substack{+5.7 \\ -2.3}$ &\vspace{0.008cm} $40$ \\\hline
       \hspace{0.25cm}  120 \newline 200 & $15$ &\hspace{0.2cm} $0.7\substack{+0.6 \\ -0.3}$\newline $0.5\substack{+0.5 \\-0.4}$ &$45$ & \hspace{0.4cm}$9.5\substack{+ 7.7\\ -4.4}$ \newline $10.9\substack{+7.8 \\-4.7}$ &$60$ \\\hline
          200& $20$& $2.0\substack{+ 1.7\\ -1.0}$ & $60$& $14.2\substack{+ 11.4\\ -6.5}$& $80$\\\hline
          120 & $40$& $ 9.1\substack{+ 6.5\\ -3.9}$  & $110$ & $ 15.6\substack{+ 11.0\\ -6.6}$ & $150$  \\
        
         \hline
             \end{tabular}

    \label{tab:Overview}
\end{table}

Between the DI irradiation rounds, sensors were annealed for 80 minutes at $60.0^\circ$C, 1100 minutes at $40.0^\circ$C, or 19 days at $20.5^\circ$C. 
These time and temperature combinations were chosen using the original Hamburg model parameters \cite{Moll:1999kv} to reach the minimum in the effective doping annealing curve. However, later results from the SI campaign indicated that the minimum effective doping concentration occurs later at higher temperatures, for example after 165 minutes at $60.0^\circ$C for FZ sensors  and after 105 minutes for EPI sensors. Based on the parameters of the SI campaign, the 26-month shutdown period at $0^\circ$C is expected to anneal the sensors beyond the levels tested here, slightly exceeding the minimum in the effective doping annealing curve.  
Table \ref{tab:Overview_ann} summarizes the offset between the performed annealing at different temperatures and the expected annealing during LS4 for the four available material-fluence combinations. This offset was calculated as the percentage deviation between the actual performed annealing of each fluence and temperature combination and the calculated expected equivalent annealing at each fluence and temperature combination occurring at $0^\circ$C during the LS4, based on the parameters of the SI campaign~\cite{diehl2026temperature}. With deficits of only 22-36\% in annealing time, the lowest annealing temperature of $20.5^\circ$C is closest to the actual operation scenario, while for $60.0^\circ$C, less than half of the annealing time equivalent to the annealing in LS4 was carried out. 

\begin{table}
    \centering
        \caption{Fractional difference between the higher expected amount of annealing time in the 26 months of LS4 (based on the Hamburg model parameters extracted in  \cite{diehl2026temperature}) and the lower performed annealing time in this study at different temperatures, calculated for each sensor (fluence and annealing temperature combination).}
 \begin{tabular}{|P{31mm}|P{31mm}|P{31mm}|P{31mm}|}
    \hline
    Material \& Fluence [$\mathrm{n_{eq}\,cm^{-2}}$] & $20.5^\circ$C & $40.0^\circ$C & $60.0^\circ$C \\\hline
    FZ \vspace{0.1cm}$4.0\cdot10^{15}$ &26\% & 44\% & 55\% \\\hline
    FZ \vspace{0.1cm} $6.0\cdot10^{15}$ &36\% & 49\% & 56\% \\\hline
    EPI  \vspace{0.1cm}$6.0\cdot10^{15}$ &30\% & 46\% & 54\% \\\hline
    EPI  \vspace{0.1cm}$1.5\cdot10^{16}$ &22\% & 51\% & 56\% \\\hline
             \end{tabular}

    \label{tab:Overview_ann}
\end{table}

The samples are glued onto custom 2-layer PCBs using electrically conductive silver paint. While the $n^+$ implant is wire-bonded to an SMA readout connector, the guard ring is bonded to ground. The sensor is biased from the backside and a PT1000 resistor is glued next to the device under test (DUT) to sample the temperature of the diode during measurements and annealing steps. Annealing is carried out on pre-heated copper blocks in a dedicated oven for $(40.0\pm0.5)^\circ$C and $(60.0\pm0.5)^\circ$C annealing, or inside a temperature stabilized cleanroom at an average temperature of $(20.5\pm1)^\circ$C. Because the sensors are not actively cooled during irradiation at JSI, they can warm up to temperatures around $(50\pm 5)^\circ$C \cite{Kieseler_2023},  leading to non-negligible annealing during the irradiation. This effect is accounted for by calculating the equivalent annealing time at a certain temperature under the assumption all annealing occurred after full fluence delivery. This calculation used the Hamburg model \cite{Moll:1999kv} with updated parameters from prior HGCAL wafer measurements~\cite{diehl2026temperature}. In-reactor annealing times for the SI campaign ranged from 2.0 to 45.9 minutes and can be found in~\cite{diehl2026temperature}. Between measurements and annealing steps, the sensors are stored at $-18^\circ$C in a freezer to prevent unintended annealing.

\section{Experimental Setup, Systematic Uncertainties and Measurements}
\label{sec:setup}

A setup based on a laser system provided by Particulars\footnote{\url{https://particulars.si/index.php}} is used to perform leakage current (IV), capacitance (CV), and charge collection (CC) measurements. 
A detailed description of the setup, including schematics, can be found in  \cite{kaluzinska2025annealing}. All measurements are performed at $(-20\pm1)^\circ$C, where temperature uncertainty is a major contributor to the systematic uncertainty across all  measurement types. 

A picoammeter connected in series between the high voltage (HV) bias supply and the DUT backside is used to measure the combined leakage current of the readout pad and the guard ring. In a separate study using samples exposed to fluences up to  $\rm2\cdot10^{14}\,n_{eq}/cm^{2}$ it was shown that the pad current, if measured individually, is about 70\% of the total current, consistently for many fluences, bias voltages and annealing times. The instrumental measurement uncertainty of the current is negligible in comparison to the uncertainty introduced by the temperature dependence. The temperature induced uncertainty is calculated by taking the difference between the measured value at $-20^\circ$C and the values scaled to $-19^\circ$C and $-21^\circ$C.

Extracting a conventional depletion voltage is no longer feasible for irradiated sensors, as $CV$ measurements exhibit strong temperature and frequency dependencies after irradiation \cite{Kieseler_2023, CAMPBELL2002402}. Consequently, we instead report the 'saturation voltage', extracted from the region of the CV curve where the DUT capacitance saturates. Although the dependence of the saturation voltage on measurement frequency changes with fluence, it was found not to affect the overall behavior over annealing time \cite{Kieseler_2023}. All capacitance measurements were performed at a frequency of 2\,kHz, using an LCR meter measurement signal of 0.5\,V. 
After receiving full fluences, extracting the saturation voltage is no longer possible for some of the thicker or highly irradiated samples. In these cases, the required voltage significantly exceeded the $900\,\text{V}$ bias limit, which was set to protect the samples and setup after discharges were observed at higher voltages in earlier measurements

To measure  charge collection, infrared laser light with a wavelength of 1064\,nm is injected at a frequency of 1\,kHz from the front side of the DUT  through a 1\,mm diameter opening in the center of the metal contact layer of the diode. Using an unirradiated $300\,\upmu$m silicon sensor, the laser intensity is tuned such that the deposited charge equals approximately the charge deposited by 40 MIPs at $-20^\circ$C. This operational point lies well within the linear dynamic range of the laser, amplifier and diode. To monitor fluctuations, the same unirradiated reference diode is measured daily, allowing appropriate correction factors to be applied to the collected charge measurements.

This procedure addresses uncertainties arising from both laser instability and environmental temperature variations. Fluctuations in ambient temperature affect both laser output intensity and the temperature stability of the DUT, which directly influences the photon absorption coefficient of silicon. Consequently, completely decoupling temperature dependence from laser intensity fluctuations is not possible. Based on fluctuations recorded over a three-year measurement period, an overall uncertainty of 5.0\% is assigned to the charge collection measurements \cite{diehl2026temperature}.  To improve measurement precision in future studies, simultaneous readings from a monitoring photodiode will be recorded to isolate and remove the impact of the laser fluctuations from the dataset.

\begin{figure}[h]
    \centering
    \includegraphics[width=0.6\linewidth]{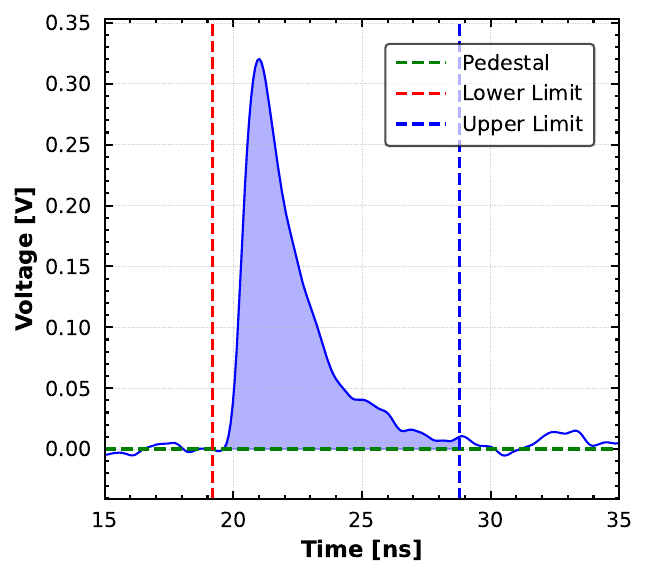}
    \caption{Individual measured waveform averaging 50 samples indicating the integration window to extract the collected charge \cite{Andersson}. }
    \label{fig:TCT_signal}
\end{figure}

The collected charge is calculated by integrating the signal waveform and dividing by the amplifier gain. For each voltage, 200 events are recorded, each including a waveform average of 50 samples in order to reduce the influence of noise. A typical individual waveform including the integration window limits is shown in Figure \ref{fig:TCT_signal}.

To position the DUT, the sensor box, which is flushed with dry air to reduce the risk of condensation, is mounted on an xy-stage. In order to find the focus point of the laser beam, the laser is mounted on a z-stage. 
Using a fiber splitter, 50\% of the light is directed to a monitoring photodiode, while the remaining 50\%  is directed to the optics system of the DUT. The signal coming from the DUT is amplified with a wide-band amplifier of 53 dB gain from the Particulars company, after being filtered by a bias-T with a $50\,\Omega$-terminated HV line to protect the amplifier and reduce noise. 
The sensor is biased from the backside, where a low pass HV-filter and a second bias-T with a $50\,\Omega$-terminated signal line  are positioned to remove additional noise from the system, particularly a recurring periodic noise that was picked up from the HV supply. 
More details about the setup and the measurement methods can be found in \cite{kaluzinska2025annealing, diehl2026temperature}.

In the following, the different parts of the measurements are divided into three groups. First, the measurements performed as a function of annealing time after the first round of irradiation from the double irradiation campaign (DI FR), second, the measurements performed as a function of annealing time after the second round of irradiation from the double irradiation campaign (DI SR) and third, all measurements from the single irradiation fluence annealing campaign (SI, \cite{diehl2026temperature}), where the irradiation to the full fluence was done directly in one step. 
\section{Saturation Voltage}
\label{sec:Neff}

The saturation voltage is extracted from the capacitance-voltage scans by fitting both the rising part of the $1/C^2$ curve and the plateau region using a linear function, with the intersection point of the two fits representing the extracted saturation voltage (see \cite{kaluzinska2025annealing}). The extraction of the saturation voltage is not possible for all samples, as it can significantly exceed the measurement limit of 900\,V. In particular, no evaluation is possible for the $300\,\upmu$m thick samples irradiated to $4\cdot10^{15}\,\mathrm{n_{eq}\,cm^{-2}}$. For the $200\,\upmu$m thick samples irradiated to $8\cdot10^{15}\,\mathrm{n_{eq}\,cm^{-2}}$ , the capacitance of the fully depleted sensor (denoted 'end-capacitance') can be measured  for the shortest annealing times. Since it is shown that it remains constant across different fluences and annealing times \cite{diehl2026temperature}, it was possible to extract the saturation voltage slightly above the measurement limit by only fitting the rising part of the slope and calculating the intersection with the assumed end-capacitance. 

\begin{figure}
    \centering
    \begin{subfigure}{\textwidth}
        \includegraphics[width=\textwidth]{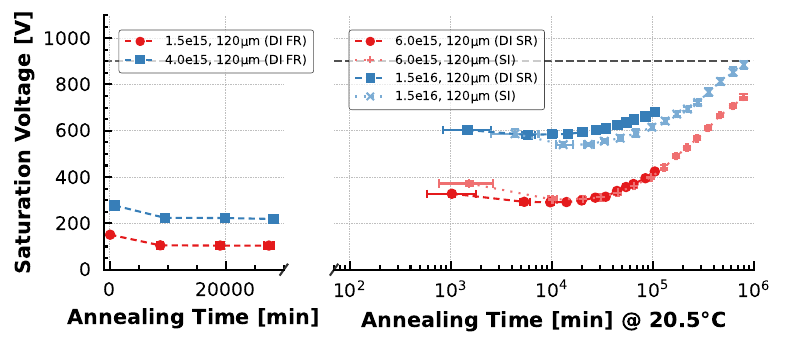}
        \caption{$120\,\upmu$m samples}
        \label{fig:Vsat_120um}
    \end{subfigure}
    \begin{subfigure}{\textwidth}
        \includegraphics[width=\textwidth]{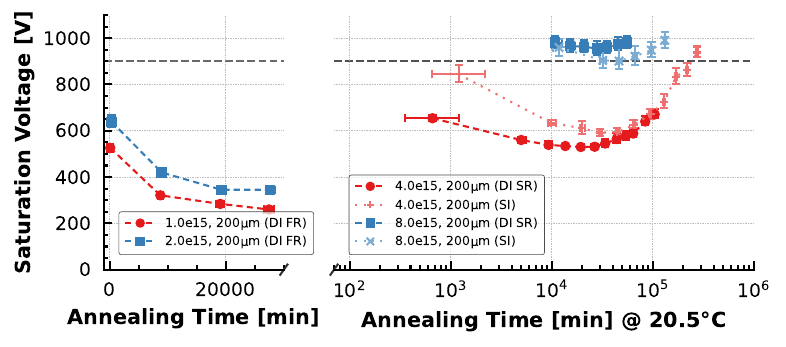}
        \caption{$200\,\upmu$m samples}
       
        \label{fig:Vsat_200um}
    \end{subfigure}
        \begin{subfigure}{\textwidth}
        \includegraphics[width=\textwidth]{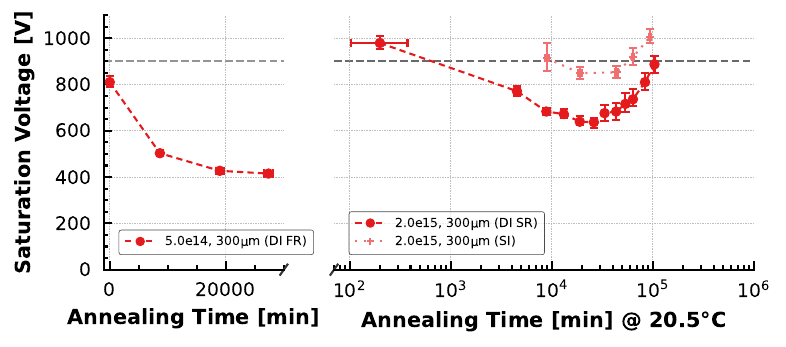}
        \caption{$300\,\upmu$m samples}
       
        \label{fig:Vsat_300um}
    \end{subfigure}
\caption{Saturation voltage dependence on the annealing time at $20.5^\circ$C for different fluences for all three campaigns. The dashed horizontal line represents the measurement limit of 900\,V. For compactness, the legends indicate the fluences without their unit "$\mathrm{n_{eq}\,cm^{-2}}$". Data for SI campaign from \cite{diehl2026temperature}.}
\label{fig:Vsat_vsann}
\end{figure}

Figure \ref{fig:Vsat_vsann} shows the saturation voltage as a function of the annealing time at $20.5^\circ$C for all three campaigns, separated for the three different thicknesses. Similar data exists for the other two temperatures, see \cite{Andersson}, but are not reported in form of figures here. The x-axis is split to separate the annealing time done in the first round of the double irradiation campaign (short annealing, linear scale in time) and the second round of the annealing campaign (longer annealing, logarithmic scale in time). Since only the defects created by a quarter of the fluence have experienced the first round of annealing and the goal is to compare the effect of this annealing on the sensor performance after the full fluence was received, the annealing time of the first round is not added for the x-axis-values of the annealing time of the second round. The in-reactor annealing time is included, as was done for the single irradiation campaign. For the second round of the double irradiation campaign, annealing was advanced into the reverse annealing dominated time until at least the same saturation voltage was reached as before any
additional annealing.

For all samples the expected decrease of saturation voltage is observed during the beneficially dominated annealing regime after the first round of irradiation (DI FR). For the FZ samples exposed to up to $6\cdot10^{15}\,\mathrm{n_{eq}\,cm^{-2}}$, the initial saturation voltage is lower for the DI SR campaign than for the SI campaign. This can be attributed to the fact that approximately one quarter of the radiation-induced defects has already experienced beneficial annealing after the first irradiation, leading to a lower overall saturation voltage. 
This behavior is much less pronounced for the $120\,\upmu$m EPI samples and the $200\,\upmu$m sensors irradiated to $8\cdot10^{15}\,\mathrm{n_{eq}\,cm^{-2}}$.
Consistently, for all fluences it can be seen that the minimum in saturation voltage is reached earlier for the DI SR samples than for the SI samples. While the reverse annealing of a quarter of defects already contributes to the increase in saturation voltage, the remaining three quarters still undergo beneficial annealing, resulting in an overall initial decrease. Compared with the SI samples, where all defects experience beneficial annealing simultaneously, the decrease in the DI SR samples is less pronounced, and the minimum saturation voltage is reached earlier because reverse annealing becomes dominant sooner.
The important factor for the performance evaluation of the silicon sensors is the initially lower saturation voltage, since only limited time at elevated temperature is expected after LS4 and after the majority of the fluence was delivered.

\begin{figure}[h]
    \centering
    \includegraphics[width=\linewidth]{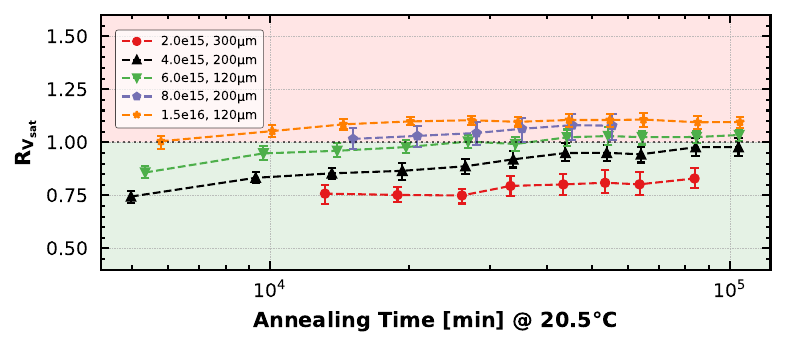}
    \caption{Ratio between the saturation voltages of the DI SR samples and the SI samples at the same target fluences as a function of annealing time at $20.5\,^\circ$C. For compactness, the legend indicates the fluences without their unit "$\mathrm{n_{eq}\,cm^{-2}}$".}
    \label{fig:Vsat_Ratio_vsannealing}
\end{figure}

For a quantitative comparison of DI SR and SI samples, the ratios of the saturation voltages as a function of the annealing time at $20.5\,^\circ$C are compared in Figure \ref{fig:Vsat_Ratio_vsannealing}. The ratio $ R_{V_{\mathrm{sat}}}$ as a function of the annealing time $t$ is calculated as
\begin{equation}
    R_{V_{\mathrm{sat}}} (t) = \frac{V_{\mathrm {DI\,SR}}(t)}{V_{\mathrm{SI}}(t)}~,
\end{equation}
where the saturation voltage of the SI campaign was linearly interpolated between two neighboring times to match the annealing times of the DI SR campaign. 
A ratio below 1.0 is considered a positive effect for the sensors that experienced annealing between irradiations. 

For short annealing times all sensors exhibit a ratio of 1.0 or lower, indicating that the annealing between the two irradiation steps had a beneficial effect on the saturation voltage. With ongoing annealing, this effect starts to decrease. For fluences below $6.0\cdot10^{15}\,\mathrm{n_{eq}\,cm^{-2}}$ the ratio remains below 1.0 throughout the entire annealing, while for the higher fluences it increases above a ratio of 1.0. In a separate, currently ongoing study there are signs that the timing of the minimum of $V_{\mathrm{sat}}$ has a certain fluence dependence and is reached later for lower fluences. The earlier minimum at higher fluences could lead to the ratio being higher, since effect from reverse annealing of a quarter of the defects could start contributing earlier. 
The beneficial effect of the intermediate annealing wears off with progressing annealing times. The increasing ratio can be explained with the earlier minimum of the saturation voltage in the DI SR samples as seen in Figure \ref{fig:Vsat_vsann}. Since these fluences represent the expected fluences at the end-of-life of the HGCAL silicon sensors at HL-LHC, where not much further annealing is expected after receiving these fluences, the negative effects only set in after annealing times that are not relevant for the actual operation scenario. The initial beneficial effect of the intermediate annealing is the important observation for the evaluation of the end-of-life performance of the detectors. 

\begin{figure}[h]
    \centering
    \includegraphics[width=\linewidth]{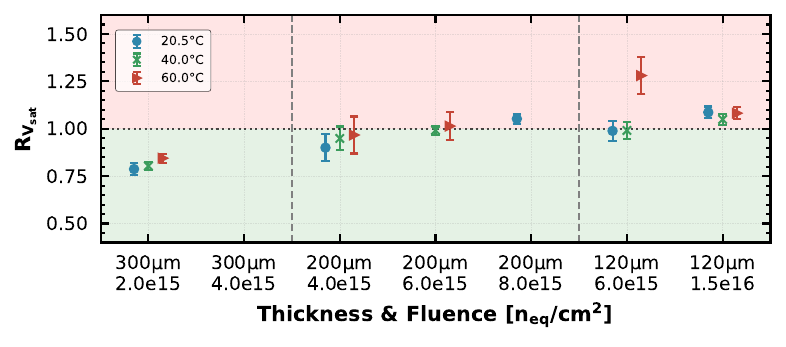}
    \caption{Averaged ratio between the saturation voltage of the DI SR samples and the SI samples at the same target fluences for all measured thickness and fluence combinations for the three different annealing temperatures. No data is available for the $300\,\upmu$m samples at  $4.0\cdot10^{15}\,\mathrm{n_{eq}\,cm^{-2}}$ as its saturation voltages lie well above the measurement limit of 900\,V.}
    \label{fig:Vsat_Ratio_summary}
\end{figure}

 Figure \ref{fig:Vsat_Ratio_summary}  shows a summary of the ratio $ R_{V_{\mathrm{sat}}}$ of all measured samples, averaged over all available annealing times, separately for the annealing temperatures $20.5\,^\circ$C,  $40.0\,^\circ$C and $60.0\,^\circ$C. The higher annealing temperatures showed a similar behavior as the presented low annealing temperature and the error bars represent the dispersion of the measured values. 
 While for $20.5\,^\circ$C, $ R_{V_{\mathrm{sat}}}$ values are mostly averaged for a time range from 5k to 105k minutes, this range runs from 200 to 3600 min for $40.0\,^\circ$C and from 20 to 680 min for $60.0\,^\circ$C. For samples with saturation voltages close to the measurement limit of 900\,V, this range is reduced, with a smallest range of 15--55k min for the $200\,\upmu$m sample irradiated to $8.0\cdot10^{15}\,\mathrm{n_{eq}\,cm^{-2}}$ as visible in Figure~\ref{fig:Vsat_Ratio_vsannealing}.
 
While the intermediate annealing generally has a beneficial effect for the thicker sensors at lower fluences, the effect is either negligible or slightly negative for the thinnest sensors. As stated above, this is because a fraction of the defects had already completed beneficial annealing before the second irradiation, causing reverse annealing to contribute earlier. As a result, the beneficial annealing phase is shortened, the minimum saturation voltage occurs earlier and at a slightly higher value than for the corresponding high-fluence samples, reducing the overall benefit of the intermediate annealing.
There is one clear outlier with the $120\,\upmu$m thick sensors at a fluence of $6.0\cdot10^{15}\,\mathrm{n_{eq}\,cm^{-2}}$ annealed at $60.0^\circ$C, having a ratio significantly above 1.0. A potential reason could be for example a slightly lower (higher) delivered fluence than the target fluence for the SI (DI) campaign sample, as there is a 10\% fluence uncertainty at the reactor in JSI. 
Except for this outlier, the ratio is very close to one, thus the negative effect for thin sensors at high fluences is small.  Generally, the beneficial effect of the in-between annealing is significantly less pronounced for the thinner sensors, which received higher fluences.

\section{Charge Collection Efficiency}
\label{sec:CCE}

\begin{figure}
    \centering
    \begin{subfigure}{0.48\textwidth}
        \includegraphics[width=\textwidth]{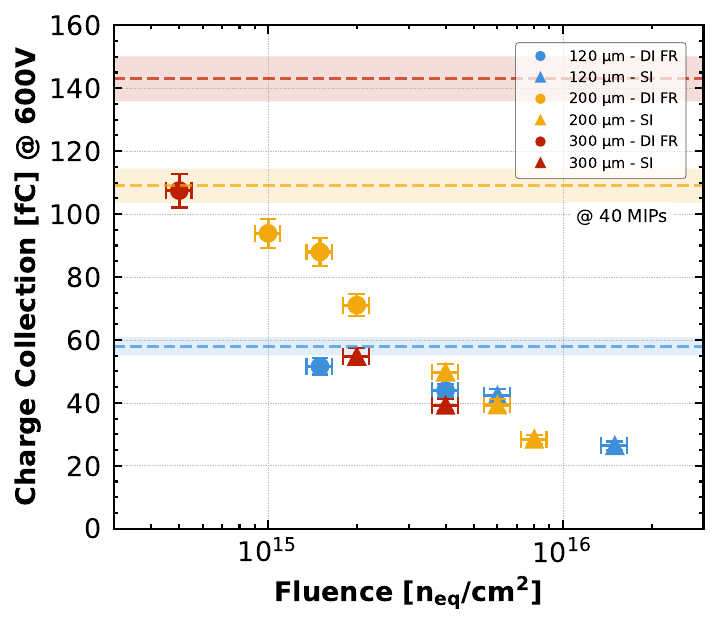}
        \caption{Collected charge}
        \label{fig:CC_vsfl}
    \end{subfigure}
    \begin{subfigure}{0.48\textwidth}
        \includegraphics[width=\textwidth]{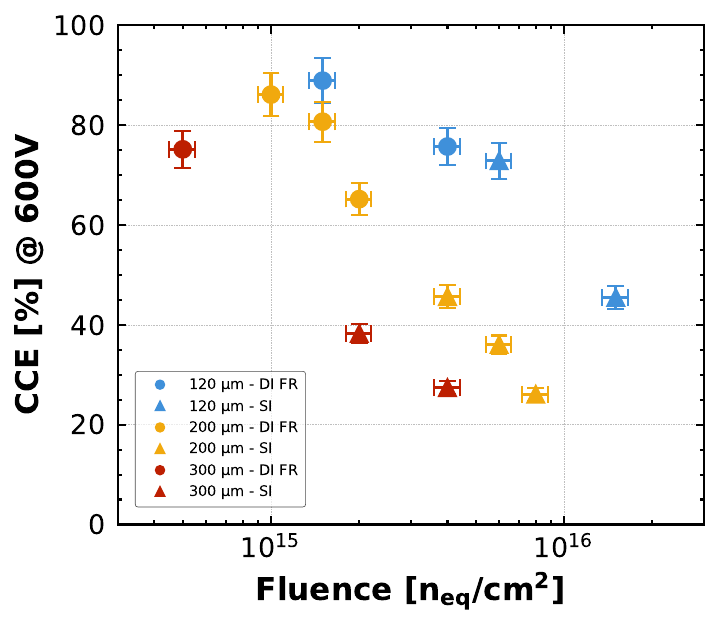}
        \caption{Charge collection efficiency}
       
        \label{fig:CCE_vsfl}
    \end{subfigure}
\caption{Charge collection and charge collection efficiency measured at 600\,V as a function of the irradiation fluence. The dashed lines in (a) represent the collected charge of the unirradiated samples of each thickness. The data is presented for a post-irradiation annealing time range from 62 to 106 minutes at $60.0^\circ$C including in-reactor annealing. Data for SI campaign from \cite{diehl2026temperature}.}
\label{fig:CCE_Fluences}
\end{figure}

\begin{figure}
    \centering
    \begin{subfigure}{\textwidth}
        \includegraphics[width=\textwidth]{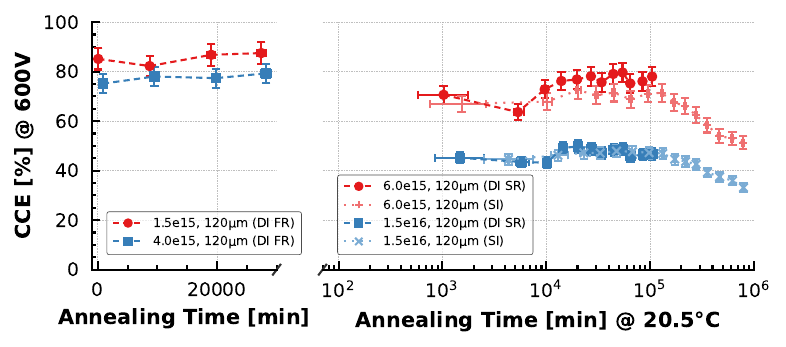}
        \caption{$120\,\upmu$m samples}
        \label{fig:CCE_600V_120}
    \end{subfigure}
    \begin{subfigure}{\textwidth}
        \includegraphics[width=\textwidth]{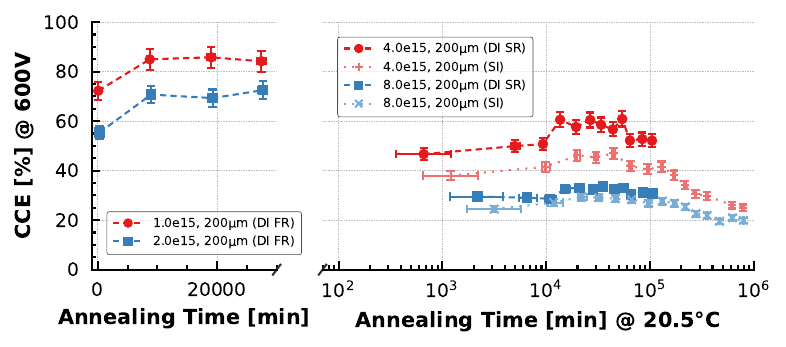}
        \caption{$200\,\upmu$m samples}
       
        \label{fig:CCE_600V_200}
    \end{subfigure}
        \begin{subfigure}{\textwidth}
        \includegraphics[width=\textwidth]{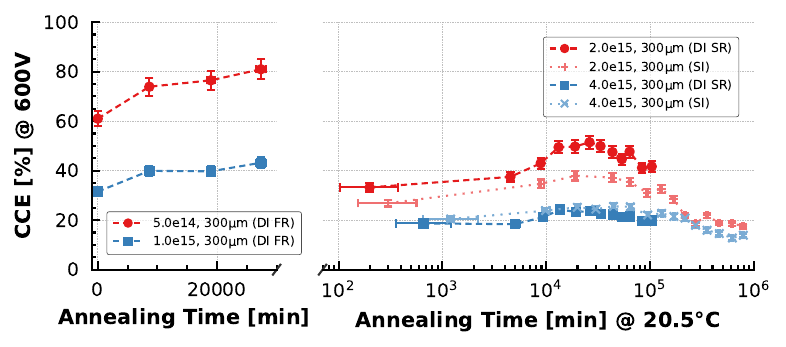}
        \caption{$300\,\upmu$m samples}
       
        \label{fig:CCE_600V_300}
    \end{subfigure}
\caption{Charge collection efficiency measured at 600\,V versus the $20.5^\circ$C annealing time. For compactness, the legends indicate the fluences without their unit "$\mathrm{n_{eq}\,cm^{-2}}$". Data for SI campaign from \cite{diehl2026temperature}.}
\label{fig:CCE_Overview}
\end{figure}

\begin{figure}[h]
    \centering
    \includegraphics[width=\linewidth]{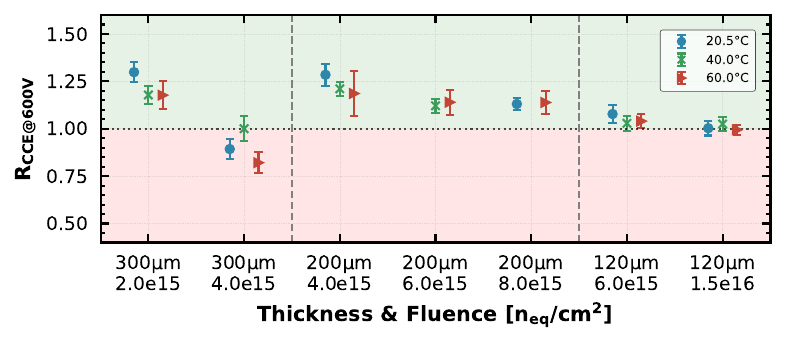}
    \caption{Averaged ratio between the CCE of the DI SR samples and the SI samples at the same full target fluences for all measured thickness and fluence combinations for the three different annealing temperatures. }
    \label{fig:CCE_Ratio_summary}
\end{figure}

The charge collection efficiency (CCE) was measured in 100\,V steps from 0\,V to 900\,V after each annealing step. As an example, in the following (Figures \ref{fig:CCE_Fluences}, \ref{fig:CCE_Overview} and \ref{fig:CCE_Ratio_summary}) the CCE measured at 600\,V is shown, which is well within the foreseen bias voltage range for the HGCAL, which is currently being optimized in terms of charge collection efficiency, power consumption and power grouping. 

Firstly, with the relatively low fluences from the DI campaign and the high fluences from the SI campaign, an evaluation over a large fluence range of  $5\cdot10^{15}$ to $1.5\cdot10^{16}\,\mathrm{n_{eq}\,cm^{-2}}$  of the charge collection (Figure \ref{fig:CC_vsfl}) and the charge collection efficiency (Figure \ref{fig:CCE_vsfl}) as a function of fluence can be done, presented in Figure \ref{fig:CCE_Fluences}. The data is evaluated after additional post-irradiation annealing for (60--80) minutes at $60.0^\circ$C, leading to an overall annealing time between 62 to 106 minutes depending on the in-reactor annealing times. 
For all thicknesses, the CCE decreases with increasing fluence. The thinner sensors have a better efficiency at the higher fluences, as expected. The absolute charge at lower fluences is higher for the thicker samples, as can be seen in the fluence region of 1.5 to $4\cdot10^{15}\,\mathrm{n_{eq}\,cm^{-2}}$  comparing the $200\,\upmu$m and $120\,\upmu$m samples. 
However, for high fluences not only the efficiency, but also the absolute charge of the thinner sensors is higher than for thick samples, as can be seen for example at $2\cdot10^{15}\,\mathrm{n_{eq}\,cm^{-2}}$, where the $200\,\upmu$m  sample has a higher absolute collected charge than the $300\,\upmu$m, proving their superior radiation hardness and confirming the choice of thinner sensors for the high-radiation regions in HGCAL.
At a fixed voltage, the thinner sensors perform better, since a larger fraction of them is depleted. Some samples can even be overdepleted, reducing the amount of trapping and thus increasing the charge collection efficiency. 

\begin{figure}[h]
    \centering
    \begin{subfigure}{0.49\textwidth}
    \includegraphics[width=\textwidth]{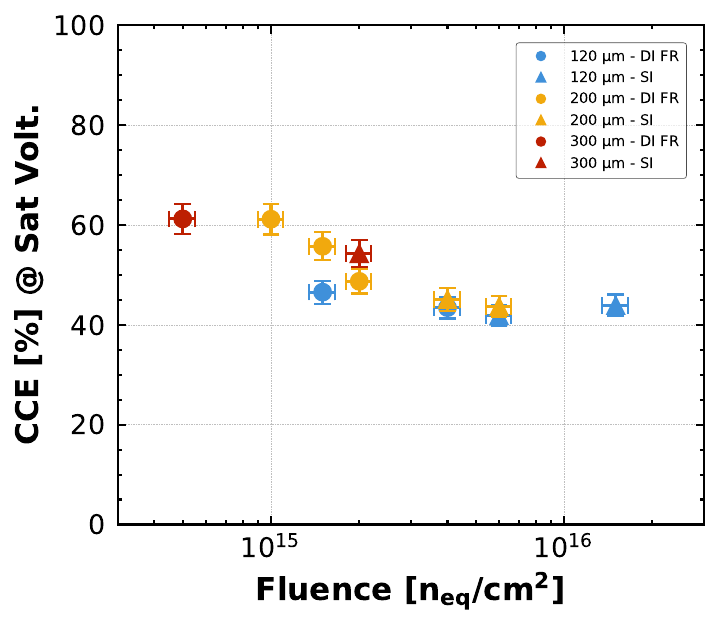}
    \subcaption{Charge collection efficiency}
    \label{fig:CCE_Vsat_fluence}
    \end{subfigure}
        \begin{subfigure}{0.49\textwidth}
    \includegraphics[width=\textwidth]{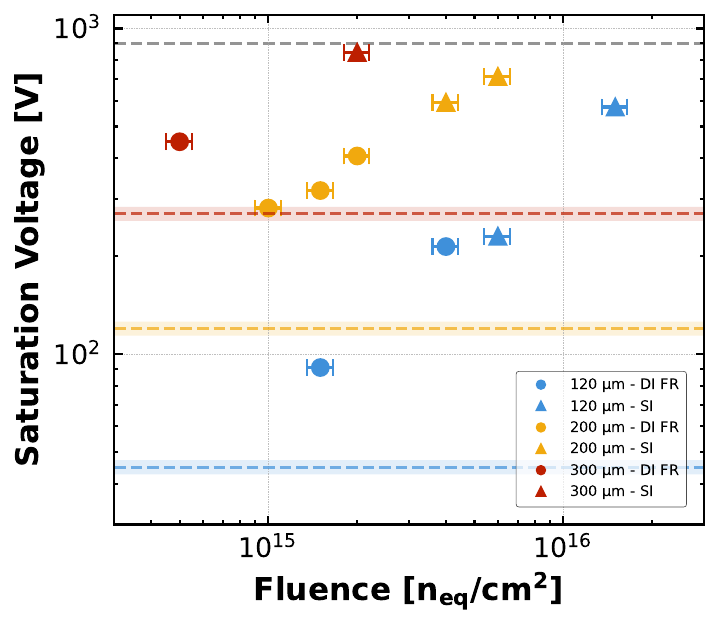}
    \subcaption{Saturation voltage}
    \label{fig:Vsat_fluence}
    \end{subfigure}
    \caption{Charge collection efficiency measured at the saturation voltage (a) and saturation voltage extracted from CV measurements (b) as a function of the fluence. The dashed lines indicate 50\% efficiency in (a) and represent the saturation voltages of the unirradiated samples of each thickness (colored) and the measurement limit of 900\,V (grey) in (b). The data is presented for a post-irradiation annealing time range from 62 to 106 minutes at $60.0^\circ$C including in-reactor annealing. Data for SI campaign from \cite{diehl2026temperature}.}
    \label{fig:CCE_Vsat}
\end{figure}

In Figure \ref{fig:CCE_Vsat_fluence}, the CCE after (60--80) minutes of additional annealing at $60.0^\circ$C is presented as a function of fluence, measured at the saturation voltage that has been extracted from the CV measurements as shown in Figure \ref{fig:Vsat_fluence}. No thicker sensors at  higher fluences are shown here, as their saturation voltage is not reached within the measurement limits. 
As can be seen, the evaluation of the CCE at the saturation voltage instead of a fixed voltage erases its dependence on the sensor thickness.
For all thicknesses, a decrease of charge collection efficiency is visible with increasing fluence. The measured values at a fixed fluence agree within these uncertainties. The observed decrease in CCE with fluence can be attributed to a larger amount of trapped charges linked to the increasing number of defects at higher fluences.

The CCE at 600\,V is presented in Figure \ref{fig:CCE_Overview} separately for the three different thicknesses as a function of annealing time for the three campaign groups DI FR, DI SR and SI, as an example for the annealing performed at $20.5^\circ$C. As expected, the charge collection efficiency increases during the first round of annealing, since the annealing time is well within the beneficial annealing range.
A drop in efficiency directly after receiving the fluence of the second round is clearly visible for all samples. 
Compared to the SI samples, the DI SR samples generally have a higher initial charge collection efficiency after receiving the full fluence. This is especially visible for thicker sensors and lower fluences. While the DI SR sensors exhibit the expected increase during beneficial annealing, the peak appears to be reached earlier, in agreement with the earlier minimum observed in the saturation voltage discussed in Section~\ref{sec:Neff}.

Figure \ref{fig:CCE_Ratio_summary} shows a summary of the ratio  $R_{{\mathrm{CCE}}}$ of all measured samples, averaged over all annealing times for $20.5\,^\circ$C,  $40.0^\circ$C and $60.0^\circ$C annealing. $R_{{\mathrm{CCE}}}$ values are averaged for a time range from about 5k to 105k minutes at $20.5\,^\circ$C, from 100 to 3800 min for $40.0\,^\circ$C and from about 20 to 680 min for $60.0\,^\circ$C.
Except for the $300\,\upmu$m thick sensors irradiated to a full fluence of $4\cdot10^{15}\,\mathrm{n_{eq}\,cm^{-2}}$, all sensors have a ratio larger than one, indicating an overall beneficial effect from the in-between annealing.
However, there is a clear dependence on both fluence and thickness. The higher the full fluence, the smaller the effect, and the thicker the sensor, the larger the beneficial effect. 
There is no clear dependence on the annealing temperature. These observations are in line with the observations of the saturation voltage discussed in Section~\ref{sec:Neff}. For the two highest fluences of the $200\,\upmu$m thick samples, one data point is missing each due to broken samples during transport in either the SI or the DI batches. 
In summary, the in-between annealing has a positive effect on the charge collection. The CCE for samples irradiated in a single round reported in \cite{diehl2026temperature} can therefore be considered the worst case scenario for HGCAL. 

\section{Leakage Current}
\label{sec:Ileak}

The leakage current is a crucial parameter for the detectors, as it is a driving factor in the power consumption. Since the saturation voltages increase with fluence such that higher operation voltages become necessary to obtain the full depletion of the sensor, it is important to evaluate that the leakage currents remain stable also at higher voltages. 
In the following the leakage current damage rate $\alpha$ is evaluated, defined as the ratio of the leakage current $I$ to the fluence $\Phi$ normalized by the sensor volume $V$:
\begin{equation}
    \alpha = \frac{I}{V \Phi}\,.
\end{equation}

\begin{figure}
    \centering
    \begin{subfigure}{0.48\textwidth}
        \includegraphics[width=\textwidth]{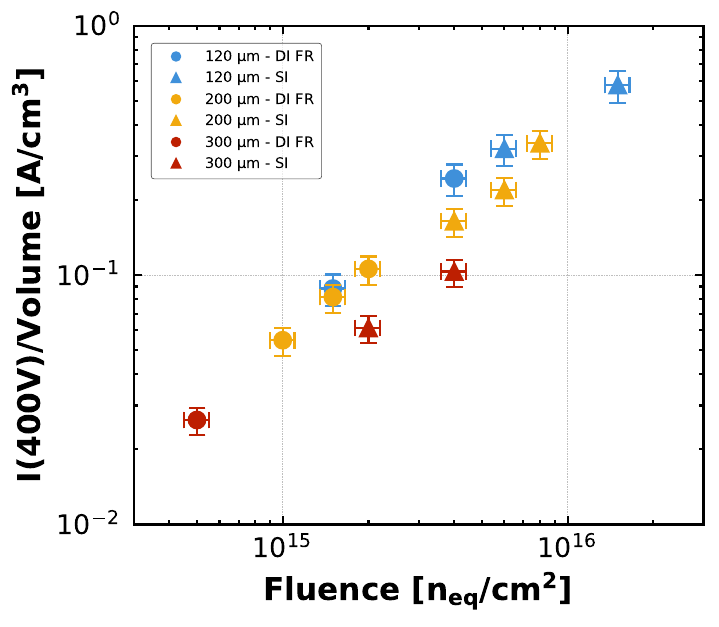}
        \caption{Current at 400\,V}
        \label{fig:Ileak}
    \end{subfigure}
    \begin{subfigure}{0.48\textwidth}
        \includegraphics[width=\textwidth]{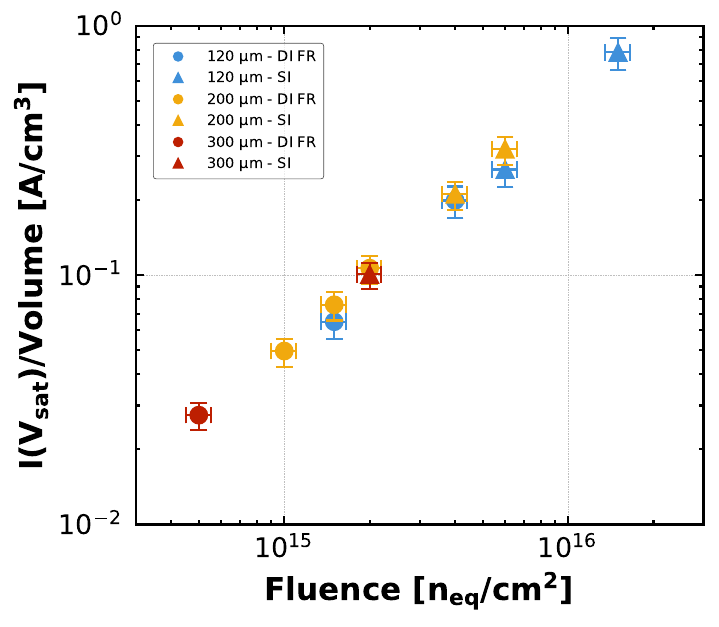}
        \caption{Current at saturation voltage}
       
        \label{fig:Ileak_Vsat}
    \end{subfigure}
\caption{Volume normalised leakage current measured at 400\,V  as a function of the irradiation fluence. The data is presented for a post-irradiation annealing time range from 62 to 106 minutes at $60.0^\circ$C including in-reactor annealing. Data for SI campaign from \cite{diehl2026temperature}.}
\label{fig:Ileak_Fluences}
\end{figure}

Ideally, the leakage current at the saturation voltage would be used to extract the damage parameter; however, considering that the saturation voltage changes with both fluence and annealing time and that it is beyond the measurement limits for some samples, a fixed voltage is used instead. In this study, 400\,V is chosen as it is within the expected range of operation voltages for the HGCAL. 
In Figure \ref{fig:Ileak_Fluences}, the volume-normalised leakage current is presented as a function of the fluence at a fixed voltage of 400\,V and at saturation voltage after (60--80) minutes of additional annealing at $60^\circ$C after irradiation. 
The expected increase of leakage current with increasing fluence is visible in both of them, however, at a fixed voltage  a clear thickness dependence is observed. For the leakage current at saturation voltage, this thickness dependence is less pronounced.

The leakage current increases beyond full depletion in irradiated sensors, which leads to an over- or underestimation of the damage parameter depending on whether the sensor is depleted or not - as can be seen in Figure \ref{fig:Ileak_Fluences}, the leakage current values align better if observed at the saturation voltage instead. 
This also makes a comparison of the damage parameter between the first and second round of irradiation not feasible, which is why the analysis only focuses on the comparison of the SI campaign and the DI SR measurements.

\begin{figure}
    \centering
    \begin{subfigure}{\textwidth}
        \includegraphics[width=\textwidth]{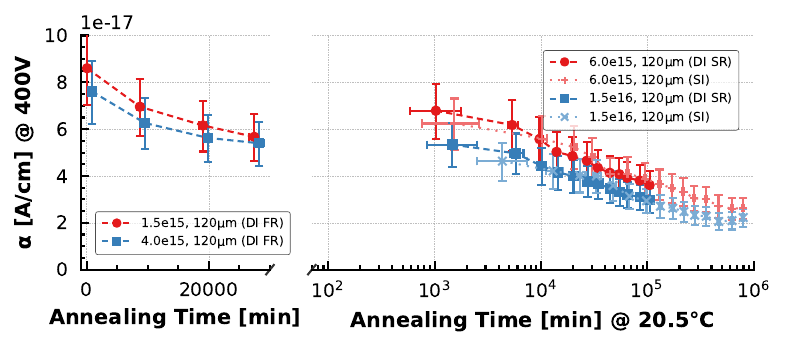}
        \caption{$120\,\upmu$m samples}
        \label{fig:Alpha_120um}
    \end{subfigure}
    \begin{subfigure}{\textwidth}
        \includegraphics[width=\textwidth]{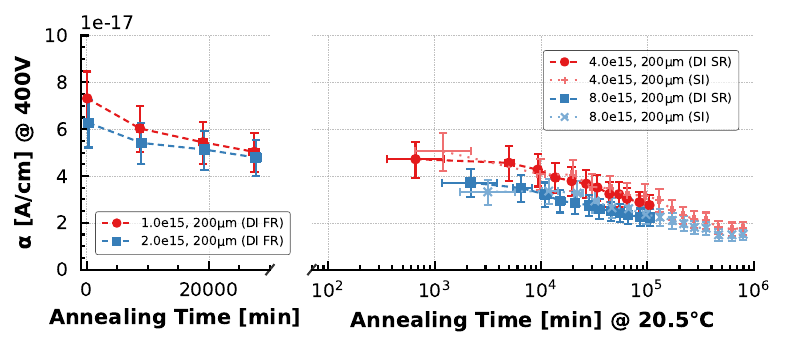}
        \caption{$200\,\upmu$m samples}
       
        \label{fig:Alpha_200um}
    \end{subfigure}
        \begin{subfigure}{\textwidth}
        \includegraphics[width=\textwidth]{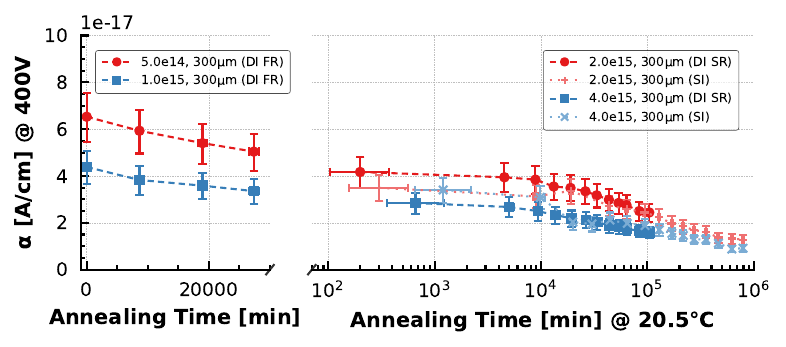}
        \caption{$300\,\upmu$m samples}
       
        \label{fig:Alpha_300um}
    \end{subfigure}
\caption{Damage parameter in dependence of the annealing time at $20.5^\circ$C. For compactness, the legends indicate the fluences without their unit "$\mathrm{n_{eq}\,cm^{-2}}$". Data for SI campaign from \cite{diehl2026temperature}.}
\label{fig:Alpha_vsann}
\end{figure}

Since the saturation voltages are similar between the DI SR and SI measurements, the comparison at a fixed voltage does not lead to significant biases. Figure \ref{fig:Alpha_vsann} shows the damage parameter in dependence of the annealing time at $20.5^\circ$C for both campaigns for the three different thicknesses.  
Unlike for the saturation voltage and the charge collection efficiency, no clear differences can be observed immediately after irradiation. With ongoing annealing, there is a trend of lower damage parameters for the DI SR samples. However, the effect of the in-between annealing on the leakage current is small enough to be dominated by the measurement uncertainties, in particular due to the strong temperature dependence of the leakage current.

\begin{figure}[h]
    \centering
    \includegraphics[width=\linewidth]{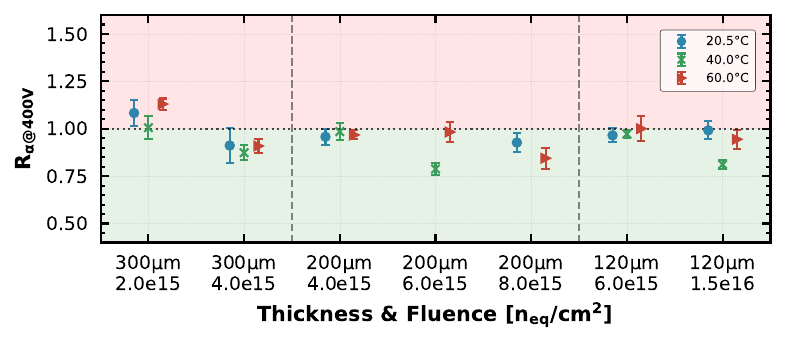}
    \caption{Averaged ratio between the damage parameter of the DI SR samples and the SI samples at the same target fluences for all measured thickness and fluence combinations for the three different annealing temperatures.}
    \label{fig:Alpha_Ratio_summary}
\end{figure}

The ratio  $R_{{\alpha}}$ between DI SR and SI campaign is evaluated again for all fluences, thicknesses and annealing temperatures, taking into account all  annealing steps performed of the DI SR campaign, as presented in Figure \ref{fig:Alpha_Ratio_summary}. 
$R_{{\alpha}}$ values are averaged for the same annealing time intervals as reported for the $R_{{\mathrm{CCE}}}$  values shown in Figure~\ref{fig:CCE_Ratio_summary}.
As for the saturation voltages, a ratio $R_{{\alpha}}$ below 1.0 signals a positive effect from the beneficial annealing. As can be seen, most samples show a ratio below 1.0 when evaluated over the full annealing time. 
This confirms the positive effect of the annealing between irradiations, as observed for the saturation voltage and charge collection efficiency. 
Unlike for those, the leakage current experiences no reverse annealing, therefore no potentially negative effects like an earlier minimum have to be considered. 
\section{Summary and Conclusion}
\label{sec:Summary}

In this study, the impact of beneficial annealing between irradiation steps on sensor performance is evaluated to simulate a simplified version of the expected operational scenario for the CMS HGCAL detector during the HL-LHC phase.

To this end, two campaigns were conducted: a Single Irradiation (SI) campaign, in which full fluence was achieved in a single exposure followed by annealing, and a Double Irradiation (DI) campaign, in which sensors were irradiated to one-quarter of the full fluence, annealed for approximately the duration dominated by beneficial annealing, irradiated to the full fluence, and subsequently annealed again. This evaluation was performed across three sensor thicknesses, five target fluences, and three distinct annealing temperatures.

Overall, annealing between irradiations demonstrated a positive effect on sensor performance, particularly immediately following the second irradiation prior to any further annealing. Averaged across all tested combinations of fluence and annealing temperature (excluding one outlier), sensors in the double-irradiation campaign exhibited a 10\% higher charge collection efficiency and a 3\% lower saturation voltage. The leakage current was 5\% lower on average, though it should be noted that leakage current measurements carry sizable uncertainties due to their strong temperature dependence. In general, intermediate annealing yields a modest improvement across all three key parameters.

The only adverse effect observed was an earlier minimum in saturation voltage, and correspondingly an earlier maximum in charge collection efficiency, for the DI SR samples compared to the SI samples. This shift occurs because a significant portion of beneficial annealing for the initial quarter-fluence defects had already taken place, causing the onset of reverse annealing for those defects to occur sooner. However, because only minimal annealing is anticipated after reaching peak fluences at the HL-LHC, this effect is not expected to significantly impact real-world operations.
Consequently, performance estimates for end-of-life conditions derived from SI-like irradiation campaigns represent a conservative, worst-case scenario. Sensor performance during actual detector operation, where irradiation and brief annealing periods alternate, is expected to be superior.

\acknowledgments
We would like to thank the CERN EP-DT SSD group and in particular Michael Moll and Ruddy Costanzi for their support and helpful discussions. For the reviews of the publication draft, we would like to thank the HGCAL editorial board and Michael Moll. We also would like to thank Marcello Mannelli for proposing the development of the infrastructure for simultaneous measurement of the IV, CV and CC.
Moreover, we thank the CERN EP R\&D programme for funding the Particulars setup and the CMS HGCAL silicon sensor group for the discussions about the results presented here.
This work has been supported by the Wolfgang Gentner Programme of the German Federal Ministry of Education and Research (grant no. 13E18CHA).

\bibliographystyle{JHEP}
\bibliography{mybibfile.bib}

\end{document}